%% file: manuscript_pgtn.tex
\documentclass[journal]{IEEEtran}
\usepackage{graphicx}
\graphicspath{{./figures/}}
\DeclareGraphicsExtensions{.pdf,.jpeg,.png}
\usepackage{iftex}
\ifXeTeX %
\usepackage[T1]{fontenc}
\usepackage{newtxtext}
\fi

\usepackage{amsthm}
\usepackage{amsmath}
\usepackage{amssymb}
\usepackage{array}
\usepackage{mathtools}
\usepackage{enumitem}
\usepackage[mathcal]{euscript}
\usepackage{booktabs}
\usepackage[caption=false,font=footnotesize]{subfig}
\usepackage{url}
\usepackage{tikz}
\usetikzlibrary{shapes.geometric, arrows.meta, positioning, calc}
\usepackage{cite} %
\usepackage[ruled,vlined,linesnumbered]{algorithm2e} %
\usepackage{balance} %
\makeatletter
\def\@textbottom{\vskip \z@ \@plus 2\baselineskip}
\let\@texttop\relax
\makeatother
\AtBeginDocument{\clubpenalty=150 \widowpenalty=150 \displaywidowpenalty=50}

\newtheorem{lemma}{Lemma}
\newtheorem{theorem}{Theorem}
\newtheorem{corollary}{Corollary}

\newtheorem{definition}{Definition} %
\theoremstyle{remark}

\begin{document}
\bstctlcite{IEEEexample:BSTcontrol}

\title{Link Modeling and Measurements for Open-Source O-RAN Standalone Private Networks}

\author{Tri~Nhu~Do,
Yosefine~Triwidyastuti,
Hamidreza~Saberkari,
Gunes~Karabulut~Kurt,
and~Jean-Fran\c{c}ois~Frigon%
\thanks{The authors are with the Department of Electrical Engineering, Polytechnique Montr\'{e}al, Montreal, QC, Canada (e-mail: \{tri-nhu.do, yosefine-2.triwidyastuti, hamidreza.saberkari, gunes.kurt, j-f.frigon\}@polymtl.ca).}%
}

\maketitle

\begin{abstract}
We implement an open-source Open Radio Access Network (O-RAN) standalone private network on a single node (split OpenAirInterface base station, core network, and near-real-time controller), which serves a commercial off-the-shelf modem over the air while a second radio acts as spectrum monitor or software user equipment.
We propose a model chain from the transmitter to the goodput that explains the modem's rate: a closed-form goodput for time-division-duplex (TDD) slots of unequal size, a slot-accounting theorem for the error floor of the initial block error ratio (BLER), the operating point of a single-target outer loop, and a break-even condition between fixed modulation and coding schemes.
With measured inputs and no fitted parameter, the theory reproduces the error floor and the goodput across transmit gains and bandwidth parts, and the dwell of the stock outer loop.
One impaired slot, the first downlink slot after the uplink, puts a floor under the initial BLER, at which the stock single-target loop settles; raw samples trace the impairment to a transient of the radio unit.
Link adaptation should therefore act per slot type: our per-slot-type outer loop about doubles the saturated goodput of the stock loop at a comparable retransmission ratio and round-trip time.
\end{abstract}


\section{Introduction}\label{sec:intro}
\begin{figure*}[!t]
\centering
\includegraphics[width=\textwidth]{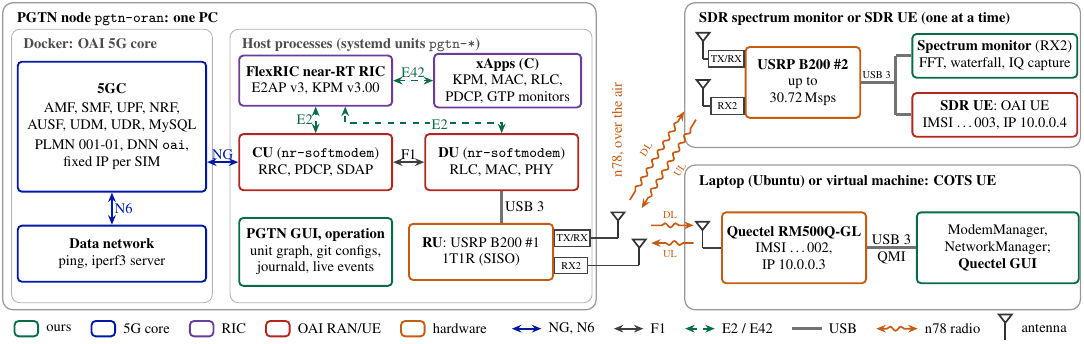}
\caption{PGTN. One PC runs the core network, the CU and DU of the gNB with a USRP B200 as radio unit, and the near-RT RIC. A second USRP is either the spectrum monitor or the OAI software UE. The UEs are served over the air (DL: downlink, UL: uplink); the host of the COTS UE is a virtual machine on the node.}
\label{fig:testbed}
\end{figure*}
Private cellular networks, run by an enterprise, a campus, or a laboratory with its own core network and on spectrum of its own, are becoming a common way to deploy dedicated wireless connectivity~\cite{Wen_JSTSP_2022}, and the standalone (SA) architecture lets such a network operate without the anchor of a public operator.
Open-source implementations of the 3GPP stack, such as OpenAirInterface (OAI)~\cite{Nikaein_CCR_2014,Kaltenberger_ComNet_2020} and srsRAN (formerly srsLTE)~\cite{GomezMiguelez_WiNTECH_2016}, run on general-purpose computers with software-defined radios (SDRs), so that a single laboratory can build a complete SA private network whose every layer can be read and changed~\cite{Sahbafard_WCNC_2023,Hakegard_Access_2024}.
Serving commercial off-the-shelf (COTS) user equipment (UE) on such a network makes the experiments representative of real devices, which a software UE alone does not guarantee~\cite{Lin_MeditCom_2026}.

The Open Radio Access Network (O-RAN) architecture adds open interfaces to this picture~\cite{Polese_COMST_2023,Bonati_ComMag_2021}.
The base station (gNB) is split into a central unit (CU), a distributed unit (DU), and a radio unit, with the CU and the DU connected over the F1 interface~\cite{3GPP_TS38401}, and both expose their state and controls over the E2 interface~\cite{Polese_COMST_2023} to a near-real-time RAN intelligent controller (near-RT RIC), such as FlexRIC~\cite{Schmidt_CoNEXT_2021}, which hosts control applications (xApps).
Such an open split gNB is inexpensive, runs on one computer, and exposes every counter and every scheduling decision, but an SDR on a USB link is not a carrier-grade radio unit~\cite{Hakegard_Access_2024}, the link adaptation and scheduling of the open stack are kept simple, and a COTS modem applies the 3GPP procedures strictly and reports little about why an attach fails or why its rate is low.
The rate of such a cell is therefore usually reported as a number rather than explained by a model.

This motivates two research questions.
The first is whether an all-in-one private network can be built that provides 5G service to COTS UEs and, on the same node, hosts an SDR UE that gives insight into both directions of the link.
The second is how the performance of such a network can be evaluated, since conventional metrics do not carry over directly: the block error ratio (BLER) that the scheduler reports is a number of retransmissions per first transmission and not the error per transmission, and the textbook goodput ignores that retransmissions fit only in the full downlink slots of a time-division-duplex (TDD) frame.

Existing testbeds answer the first question only in part.
Large facilities run open stacks at scale: Colosseum emulates radio channels in hardware~\cite{Bonati_DySPAN_2021}, POWDER offers city-scale radios~\cite{Breen_WiNTECH_2020}, OpenRAN Gym ties data collection and xApp testing to such platforms~\cite{Bonati_ComNet_2023}, and X5G combines OAI with accelerated physical layers and commercial radio units in a private O-RAN network~\cite{Villa_TMC_2025}.
They rely on many machines, dedicated hardware, or shared access, so a single research group can neither reproduce them nor instrument every layer freely.
At the other end of the scale, single-node SA deployments on SDRs have been characterized in coverage, data rate, and latency and compared with theoretical expectations~\cite{Sahbafard_WCNC_2023,Hakegard_Access_2024}, the OAI software UE has been compared with a COTS UE in an SA network~\cite{Lin_MeditCom_2026}, and an all-in-one OAI SA testbed has been used to show that the key performance indicators of an open RAN are sensitive to mobility and can be forecast by artificial intelligence~\cite{Do_RIVF_2025}.
These works report what a deployment achieves, not why: to the best of our knowledge, none of them combines on one node a COTS UE, an SDR UE, a near-RT RIC, a view of the radio signal of the live cell, and the per-slot error counts needed to explain the rate.
To answer the first question, we present the Poly-Grames Telecom Network (PGTN), an O-RAN SA private network on a single node that runs the core network, a split gNB, and a near-RT RIC, serves a COTS modem over the air, and uses a second SDR either as an SDR UE or as a receive-only spectrum monitor, with per-slot error counters added to the DU (Fig.~\ref{fig:testbed}).

To answer the second question, we propose a chain of models from the transmitted waveform to the goodput and redefine the metrics along it: the initial BLER, on which the outer loop acts, the slot occupancy, the negative-acknowledgment ratio of each slot type, and the goodput.
On these models we develop a theory of the slot-limited link, from a slot-accounting theorem for the error floor of the initial BLER and the operating point of the outer loop to an estimate of the goodput that the loop forgoes.
This analysis differs from existing work in two ways: testbed studies compare their measured rates with the theoretical peak of the cell~\cite{Sahbafard_WCNC_2023,Hakegard_Access_2024} but do not model the gap, and link adaptation steers the modulation and coding scheme (MCS) towards a single BLER target~\cite{Pellaco_SPAWC_2020,Forbes_AERO_2026}, whereas here the error model is a threshold on the spectral efficiency, its error-floor level comes from the TDD structure rather than from the decoder, and a common BLER target across slot types is shown to limit the rate.
LTE supports channel-state reporting by configured subframe set~\cite{3GPP_TS36213}; here the slot dependence comes from the radio unit and is found by per-slot error counters, without a report of the UE.
The validation yields the central finding: one impaired TDD slot, the first downlink slot after the uplink slot, puts a floor under the initial BLER at a level set by the frame and by the share of new blocks that the slot carries, the stock single-target outer loop settles at that slot's limit and delivers about half the goodput of per-slot-type adaptation, and raw samples of the live cell trace the impairment to a transient of the radio unit.

Our contributions are summarized as follows.
\begin{itemize}
  \item We adapt the power complementary cumulative distribution function (CCDF), a standard measure of transmitter compression, to a live TDD cell observed over the air: the test compares the symbol-normalized power of the loaded downlink symbols with the exponential law of cyclic-prefix orthogonal frequency-division multiplexing (CP-OFDM) and needs no calibrated receiver (Section~\ref{subsec:ccdf}).
  \item We derive a closed-form goodput model for a TDD cell with unequal slot sizes, in which retransmissions must stay in the full downlink slots, and a theory of the slot-limited link that explains the error floor of the initial BLER from the slot count and the new-block share of the failing slot and gives in closed form the operating point and the dwell of the outer loop, the break-even between MCSs, and an estimate of the goodput that the loop forgoes (Sections~\ref{subsec:goodput} and~\ref{sec:ibler}).
  \item We build PGTN, an open-source O-RAN SA private network on a single node, instrumented so that a commercial-UE bring-up becomes a measurement: the waveform on a second radio, the modem and the traffic on one clock, per-slot error counters in the distributed unit, and a versioned service setup (Section~\ref{sec:testbed}).
  \item We validate the slot accounting, the error-floor levels, the goodput model, the dwell of the stock outer loop, and the break-even ordering on the radio cell over the whole MCS table, with repeated loads across transmit gains, bandwidth parts, and TDD patterns, measured inputs, and no fitted parameter (Section~\ref{sec:validation}).
  \item We show that the stock single-target outer loop delivers about half the goodput of per-slot-type adaptation, trace the impairment to a transient of the radio unit, and implement a per-slot-type outer loop that about doubles the goodput at a comparable retransmission ratio and a similar light-load round-trip time: link adaptation in a TDD cell should act per slot type.
\end{itemize}
Section~\ref{sec:model} describes the TDD frame and proposes the link model, Section~\ref{sec:ibler} analyzes it, Section~\ref{sec:testbed} describes the implementation of PGTN, Section~\ref{sec:validation} validates the analysis on the radio cell, and Section~\ref{sec:conclusion} concludes the paper.

\section{System Model and Proposed Link Model}\label{sec:model}
We describe the signals of the TDD frame and then model the link as one chain from the transmitter to the goodput (Fig.~\ref{fig:chain}).

\subsection{Downlink and Uplink Signals in the DDDSU TDD Frame}\label{subsec:frame}
\begin{figure}[t]
\centering
\includegraphics[width=\columnwidth]{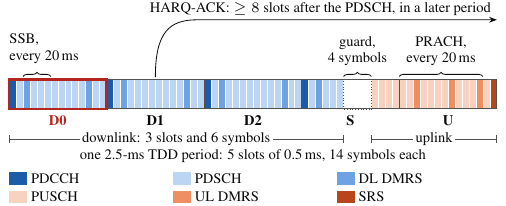}
\caption{One \(2.5\,\mathrm{ms}\) TDD period. D0, D1, D2: full downlink slots; S: special slot (\(6\) downlink, \(4\) guard, \(4\) uplink symbols); U: uplink slot. D0 (framed) is the first full downlink slot after the uplink slot.}
\label{fig:frame}
\end{figure}

Downlink and uplink share one carrier in time: a \(10\,\mathrm{ms}\) frame holds four DDDSU periods (Fig.~\ref{fig:frame}, Table~\ref{tab:cell}).
The DU transmits CP-OFDM with numerology \(\mu=1\) (\(14\) symbols per \(0.5\,\mathrm{ms}\) slot, \(51\) PRBs \(\times\,12=612\) active subcarriers), without windowing and with empty symbols sent as zeros.

\begin{table}[t]
\centering
\caption{Cell and Outer-Loop Parameters}
\label{tab:cell}
\footnotesize
\begin{tabular}{@{}>{\raggedright\arraybackslash}p{0.21\columnwidth}>{\raggedright\arraybackslash}p{\dimexpr0.79\columnwidth-2\tabcolsep\relax}@{}}
\toprule
Item & Value \\
\midrule
Band, duplex & n78, TDD, DDDSU (\(2.5\,\mathrm{ms}\)), special slot 6:4:4 symbols \\
TDD frame & \(N_D=3\), \(N_S=1\), \(N_U=1\), \(n_p=400\,\mathrm{s}^{-1}\); \(N'_{\mathrm{RE}}=144\) (D), \(54\) (S), \(138\) (U) \\
Carrier & \(3309.42\,\mathrm{MHz}\), \(51\) PRB at \(30\,\mathrm{kHz}\) (\(20\,\mathrm{MHz}\)) \\
Waveform & CP-OFDM, \(1024\)-point FFT at \(30.72\,\mathrm{Msps}\) \\
Outer loop & stock OAI, BLER targets \(0.05/0.15\), update every \(100\,\mathrm{ms}\), filter coefficient \(0.9\) \\
\bottomrule
\end{tabular}
\end{table}

\emph{Downlink.}
The physical downlink shared channel (PDSCH) fills symbols \(1\)--\(13\) of a full slot, after a one-symbol control region, and symbols \(1\)--\(5\) of the special slot; two symbols of a full slot and one of the special slot carry demodulation reference signals (DMRS).
The first full downlink slot after the uplink slot is D0 (slots \(0\), \(5\), \(10\), and \(15\) of the frame), followed by D1 and D2; these unequal slots set the transport-block sizes of Section~\ref{subsec:goodput}.

\emph{Uplink.}
The physical uplink shared channel (PUSCH) fills symbols \(0\)--\(12\) of the uplink slot, three of them with DMRS, and the last symbol carries the sounding reference signal (SRS).
The UE acknowledges a PDSCH by hybrid automatic repeat request (HARQ) feedback at least \(8\) slots later.

\subsection{Radio Nodes, Transmitted Signal, and Transmit Power}\label{subsec:nodes}
The cell has four radio nodes: the gNB \(\mathsf{B}\), the COTS UE \(\mathsf{C}\), the SDR UE \(\mathsf{R}\), and the spectrum monitor \(\mathsf{M}\), which only receives and records the downlink (Section~\ref{subsec:instrument}).
A transmitter sends OFDM symbols; symbol \(l\) carries the data symbols \(X_{l,k}\) on \(K\) active subcarriers \(\mathcal{K}_l\) of an \(N\)-point inverse FFT~\cite{3GPP_TS38211}:
\begin{equation}
x_l[n]=\frac{1}{\sqrt{N}}\sum_{k\in\mathcal{K}_l}X_{l,k}\,e^{j2\pi kn/N},\qquad n=0,\dots,N-1.
\label{eq:ofdm}
\end{equation}
Node \(\mathsf{B}\) sends \eqref{eq:ofdm} at a digital backoff \(\mathrm{bo}_{\mathrm{tx}}\) below full scale through an RF attenuation \(\mathrm{att}_{\mathrm{tx}}\), both in dB; the radio is uncalibrated, so we use its transmit power relative to the reference setting \((\mathrm{att}_0,\mathrm{bo}_0)=(1,36)\,\mathrm{dB}\),
\begin{equation}
\Delta P_{\mathrm{tx}}=-(\mathrm{att}_{\mathrm{tx}}-\mathrm{att}_0)-(\mathrm{bo}_{\mathrm{tx}}-\mathrm{bo}_0)\quad\text{dB}.
\label{eq:ptx}
\end{equation}

\subsection{Channel, Received Signal, and the SINR per Slot Type}\label{subsec:sinr}
The path between two nodes is shorter than the cyclic prefix, and a receiver, \(\mathsf{C}\), \(\mathsf{R}\), or \(\mathsf{M}\) in the downlink and \(\mathsf{B}\) in the uplink, sees
\begin{equation}
y[n]=e^{j2\pi\varepsilon n/N}\,(h*x)[n]+w[n],
\label{eq:rx}
\end{equation}
where \(\varepsilon\) is the carrier offset between the free-running radios, normalized to the subcarrier spacing; a receiver can estimate it over the cyclic prefix~\cite{vandeBeek_TSP_1997}, and a small residual offset leaves inter-carrier interference of relative power about \((\pi\varepsilon)^2/3\)~\cite{Moose_TCOM_1994}.
A UE reports its received power as the reference-signal received power (RSRP) \(P\) in dBm.
Because the impairments of a TDD cell need not be the same in every slot, the basic quantity of the model is the signal-to-interference-plus-noise ratio (SINR) of slot type \(s\in\mathcal{S}=\{\mathrm{D0},\mathrm{D1},\dots,\mathrm{S}\}\),
\begin{equation}
\frac{1}{\mathrm{SINR}_s}=\frac{1}{\gamma_s}+\frac{(\pi\varepsilon)^2}{3}+\frac{1}{\Gamma_{\mathrm{tx}}}+\frac{1}{\Gamma_s},
\label{eq:sinr}
\end{equation}
where \(\gamma_s\) is the signal-to-noise ratio (SNR), \(1/\Gamma_{\mathrm{tx}}\) the relative power of the transmitter distortion, and \(1/\Gamma_s\) that of an impairment specific to slot type \(s\), zero for an unimpaired slot.
Appendix~\ref{app:ccdf} gives the third term for a hard clipper.

\subsection{Link Performance Metrics Defined on the DU Counters}\label{subsec:kpi}
For each UE the DU counts the new transport blocks (TBs), the retransmissions, and the bytes of the new TBs, and, per slot type, the first transmissions and their NACKs (Section~\ref{subsec:instrument}). From these counts we define the metrics of the link.
\begin{definition}[Initial BLER and per-transmission error]\label{def:ibler}
The initial BLER and the per-transmission error are
\begin{equation}
\mathrm{iBLER}=\frac{\text{retx.}}{\text{new TBs}},\qquad
\beta=\frac{\text{retx.}}{\text{all TBs}}=\frac{\mathrm{iBLER}}{1+\mathrm{iBLER}}.
\label{eq:ibler}
\end{equation}
\end{definition}
Under assumption (A2) of Section~\ref{subsec:goodput} and over a window with balanced edges, \(\mathrm{iBLER}\) is the probability that a first transmission is retransmitted, after a NACK or a missed acknowledgment, and \(\beta\) is that probability for any transmission; OAI's outer loop measures and filters the first retransmissions per first transmission (Section~\ref{subsec:loop}), the same ratio under (A2).
\begin{definition}[Per-slot metrics]\label{def:perslot}
For slot type \(s\), the NACK ratio \(q_s\) is the fraction of first transmissions in \(s\) that are negatively acknowledged or not acknowledged, both of which trigger a retransmission, and the new-block share \(\omega_s\) is the fraction of all new TBs that are sent in \(s\).
\end{definition}
\begin{definition}[Goodput and slot occupancy]\label{def:goodput}
The goodput is the number of bits of new TBs delivered per second at the MAC layer, headers included and retransmissions not counted again. The slot occupancy \(\eta\) is the fraction of the downlink-capable slots that carry a TB.
\end{definition}

\subsection{Over-the-Air Power CCDF Test of Transmitter Linearity}\label{subsec:ccdf}
A fully loaded symbol \eqref{eq:ofdm} is a sum of many independent subcarriers, so \(x_l[n]\) is close to circular complex Gaussian, and its power normalized by the mean power of the same symbol,
\begin{equation}
\psi \triangleq \frac{|x_l[n]|^2}{\frac{1}{N}\sum_{n'}|x_l[n']|^2},
\label{eq:psi}
\end{equation}
is, for many active subcarriers, close to exponential with unit mean~\cite{Ochiai_TCOM_2001}:
\begin{equation}
\Pr\{\psi>\xi\}\approx e^{-\xi}.
\label{eq:ccdf}
\end{equation}
The peak of a symbol is the largest of about \(K\) nearly independent values of \(\psi\), so the peak-to-average power ratio (PAPR) exceeded by a fraction \(\delta\) of the symbols is
\begin{equation}
\mathrm{PAPR}_{1-\delta}\approx \ln\frac{K}{\delta},
\label{eq:papr}
\end{equation}
whose exact form is given in Appendix~\ref{app:ccdf}.
A compressing transmitter cuts the tail of \eqref{eq:ccdf} and lowers \eqref{eq:papr}, which is how the power CCDF reveals compression on a signal analyzer; we apply it to the live cell over the air.
\begin{definition}[Power CCDF test]\label{def:ccdf}
On the fully loaded downlink symbols recorded by the uncalibrated monitor \(\mathsf{M}\), the power CCDF test compares the empirical CCDF of \eqref{eq:psi} with \eqref{eq:ccdf} and the empirical \((1-\delta)\)-quantile of the symbol PAPR with \eqref{eq:papr}. The transmitter passes if the measured tail at a level \(\xi_0\), a power ratio, lies within a relative tolerance \(\tau\) of \(e^{-\xi_0}\).
\end{definition}
Because \eqref{eq:psi} divides by the power of the same symbol, the unknown gain of the monitor cancels, so the test needs no calibrated receiver.

\subsection{Proposed Goodput Model Structured by the TDD Frame}\label{subsec:goodput}
MCS \(m\) sets the modulation order \(Q_m\) and the code rate \(R_m\), so its spectral efficiency is \(R_mQ_m\) bits per resource element (b/RE).
On \(n_{\mathrm{PRB}}\) PRBs with \(N'_{\mathrm{RE}}\) data resource elements each, a TB carries
\begin{equation}
N_{\mathrm{info}}=N'_{\mathrm{RE}}\,n_{\mathrm{PRB}}\,R_m Q_m
\label{eq:ninfo}
\end{equation}
information bits, which TS~38.214 quantizes to the TB size~\cite{3GPP_TS38214}.
Here \(N'_{\mathrm{RE}}=12N_{\mathrm{sym}}-N_{\mathrm{DM}}\), with \(N_{\mathrm{sym}}\) the data symbols of the slot and \(N_{\mathrm{DM}}\) the resource elements per PRB taken by DMRS (Section~\ref{subsec:frame}, Table~\ref{tab:cell}), and we write \(T_D(m)\) and \(T_S(m)\) for the TB sizes of a full downlink slot and of the special slot.
The model rests on three assumptions, which we check on the cell in Section~\ref{sec:validation}:
\begin{itemize}[leftmargin=2.6em, itemsep=1pt, topsep=2pt]
\item[(A1)] \emph{Saturation:} every occasion that the scheduler uses carries exactly one TB, new or retransmitted.
\item[(A2)] \emph{Below the cliff:} every failed first transmission is retransmitted exactly once, and that retransmission succeeds.
\item[(A3)] \emph{Retransmission rule:} retransmissions are sent in full downlink slots only.
\end{itemize}
(A3) is a rule of the scheduler: a retransmission repeats the same TB, a block sized for a full slot does not fit in the special slot, and we take the special slot to carry new data only, which the special-slot share \eqref{eq:alphaS} confirms on the cell (Section~\ref{subsec:val_theory}).
On this cell the PDSCH occasions that carry no UE data fall on the first downlink slot of the period, where system information is sent, so the
\begin{equation}
U=(1-\eta)(N_D+N_S)
\label{eq:U}
\end{equation}
unused occasions of a TDD period of \(N_D\) full and \(N_S\) special slots are full-slot occasions.
The full slots then carry \(n_D\) new blocks and all the retransmissions, and with \(\mathrm{iBLER}\) retransmissions per new block their \(N_D-U\) used occasions are filled when \(n_D+\mathrm{iBLER}\,(n_D+N_S)=N_D-U\), that is, when
\begin{equation}
n_D=\frac{N_D-U-\mathrm{iBLER}\,N_S}{1+\mathrm{iBLER}}.
\label{eq:nd}
\end{equation}
\begin{definition}[Proposed TDD-structured goodput model]\label{def:gpmodel}
Under (A1)--(A3), with a new block in every special slot, a TDD cell with \(n_p\) periods per second and slot occupancy \(\eta\) delivers the goodput
\begin{equation}
R(m)=n_p\big[n_D\,T_D(m)+N_S\,T_S(m)\big],
\label{eq:goodput}
\end{equation}
with \(n_D\) from \eqref{eq:nd} and \(U\) from \eqref{eq:U}.
\end{definition}
Unlike the usual form \(\eta\, n_s \bar T/(1+\mathrm{iBLER})\), with \(n_s\) the downlink-capable slots per second and \(\bar T\) the mean TB size over all slots, \eqref{eq:goodput} charges the retransmissions and the unused occasions to the full slots only, as the scheduler does; scaling \eqref{eq:goodput} at \(U=0\) by \(\eta\) instead overestimates the rate by \(n_p(1-\eta)N_S(T_D-T_S)\).

\emph{Uplink.}
Uplink retransmissions use the same slot type, so with \(N_U\) uplink slots per period
\begin{equation}
R_{\mathrm{UL}}(m)=\eta_{\mathrm{UL}}\, n_p\, N_U\, \frac{\overline{T_U(m)}}{1+\mathrm{iBLER}},
\label{eq:ulrate}
\end{equation}
where \(\eta_{\mathrm{UL}}\) is the uplink occupancy, the fraction of the uplink slots that carry a TB of the UE, and \(\overline{T_U(m)}\) is the mean TB size of its new uplink TBs, over their PRB allocations. These allocations are read from the DU log, so \eqref{eq:ulrate} is a measured-allocation model rather than a closed form.

\subsection{Proposed Threshold Model of the Downlink Initial BLER}\label{subsec:stepmodel}
\begin{definition}[Threshold model of the initial BLER]\label{def:step}
The threshold model of the initial BLER is, for \(m\le m_c\),
\begin{equation}
p(m)=\begin{cases}
0 & \text{if } R_m Q_m \le \theta,\\
p_1 & \text{if } R_m Q_m > \theta,
\end{cases}
\label{eq:step}
\end{equation}
with threshold \(\theta\) and error floor \(p_1\). MCS \(m\) is sub-threshold if \(R_mQ_m\le\theta\), and on the error floor if \(R_mQ_m>\theta\) and \(m\le m_c\), where the decoding cliff \(m_c\) is the highest MCS at which the slots other than the failing one still decode and (A2) holds; an MCS is below the cliff if \(m\le m_c\).
\end{definition}
The threshold is on the spectral efficiency and not on the MCS index, so the model applies unchanged to the 64QAM and 256QAM tables.
We take \(R_mQ_m\) to increase with \(m\), which the 64QAM table violates only at one change of modulation order.
We call \(p_1\) an error floor because, for an MCS above the threshold, it does not fall as the SINR of the unimpaired slots grows; its level follows from the slot count with no free parameter (Section~\ref{subsec:step}).
The threshold itself belongs to the impaired slot and depends on the transmitter and on the receiver; we measure it (Section~\ref{subsec:val_cause}).

\section{Performance Analysis of the Proposed Link Model and Link Adaptation}\label{sec:ibler}
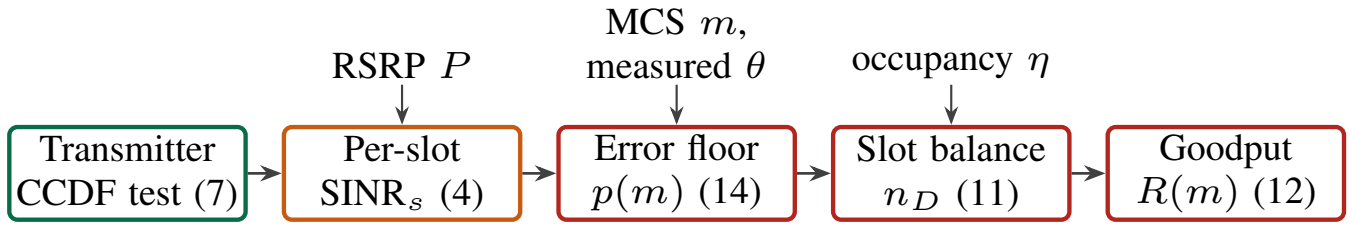
\begin{figure}[t]
\centering
\definecolor{tndgreen}{HTML}{086C46}\definecolor{tndorange}{HTML}{C75B12}\definecolor{tndred}{HTML}{B3261E}%
\resizebox{\columnwidth}{!}{%
\begin{tikzpicture}[font=\scriptsize, node distance=2.2mm,
  blk/.style={draw, line width=0.8pt, rounded corners=1.5pt, align=center, minimum height=6mm, text width=14.6mm, inner sep=1pt},
  arr/.style={-{Stealth[length=1.4mm]}, line width=0.5pt, draw=black!75},
  inp/.style={-{Stealth[length=1.2mm]}, line width=0.4pt, draw=black!75}]
\node[blk, draw=tndgreen] (tx) {Transmitter\\CCDF test \eqref{eq:ccdf}};
\node[blk, draw=tndorange, right=of tx] (sinr) {Per-slot\\SINR\(_s\) \eqref{eq:sinr}};
\node[blk, draw=tndred, right=of sinr] (step) {Error floor\\\(p(m)\) \eqref{eq:step}};
\node[blk, draw=tndred, right=of step] (nd) {Slot balance\\\(n_D\) \eqref{eq:nd}};
\node[blk, draw=tndred, right=of nd] (rate) {Goodput\\\(R(m)\) \eqref{eq:goodput}};
\draw[arr] (tx) -- (sinr); \draw[arr] (sinr) -- (step); \draw[arr] (step) -- (nd); \draw[arr] (nd) -- (rate);
\draw[inp] ([yshift=2.6mm]sinr.north) node[above, inner sep=1pt] {RSRP \(P\)} -- (sinr.north);
\draw[inp] ([yshift=2.6mm]step.north) node[above, inner sep=1pt, align=center] {MCS \(m\),\\measured \(\theta\)} -- (step.north);
\draw[inp] ([yshift=2.6mm]nd.north) node[above, inner sep=1pt] {occupancy \(\eta\)} -- (nd.north);
\end{tikzpicture}}
\caption{Model chain from the transmitter to the goodput, with its inputs: the RSRP \(P\), the MCS \(m\) with the threshold \(\theta\), and the slot occupancy \(\eta\). The threshold \(\theta\) is measured, not derived from the RSRP. Edge colors as in Fig.~\ref{fig:testbed}: monitor (green), radio (orange), DU (red).}
\label{fig:chain}
\end{figure}

Under (A1)--(A3), the analysis of the model chain of Fig.~\ref{fig:chain} answers four questions in order: how the failures of one slot enter the initial BLER (Theorem~\ref{thm:slots}), at what level they hold it (Corollary~\ref{cor:heights}), what the outer loop does in response (Lemma~\ref{lem:loop}, Corollary~\ref{cor:dwell}), and what rate it loses and how to recover it (Theorems~\ref{thm:breakeven} and~\ref{thm:gap}, Section~\ref{subsec:psolla}).

\subsection{Slot Accounting of New Blocks and Retransmissions}\label{subsec:slotacc}
With the \(U\) unused occasions per period of \eqref{eq:U}, \(O=N_D+N_S-U\) occasions per period are used.
Let slot type \(s\in\mathcal{S}\) carry \(c_s\) new blocks per period on average, let \(q_s\) be the NACK ratio of their first transmissions, and let \(F=\sum_s c_s q_s\) be the number of failed first transmissions per period.
The goodput model takes the initial BLER as given; the first step expresses it by what each slot does.

\begin{theorem}[Slot accounting]\label{thm:slots}
Under (A1) and (A2), in the long run or over a window with balanced edges, a period carries on average \(O-F\) new blocks and \(F\) retransmissions, and
\begin{equation}
\mathrm{iBLER}=\frac{F}{O-F}=\sum_s \omega_s\, q_s,\qquad \omega_s=\frac{c_s}{O-F},
\label{eq:identity}
\end{equation}
where \(\omega_s\) is the new-block share of Definition~\ref{def:perslot}.
\end{theorem}
\emph{Proof:} See Appendix~\ref{app:slots}.
Two consequences follow from the same count.
The per-transmission error is the fraction of used occasions that fail,
\begin{equation}
\beta=F/O,
\label{eq:eps}
\end{equation}
and, if (A3) holds and the special slots are fully used, the special-slot share is
\begin{equation}
\omega_S=N_S\,(1+\mathrm{iBLER})/(N_D+N_S-U).
\label{eq:alphaS}
\end{equation}
Equation~\eqref{eq:alphaS} is \eqref{eq:nd} written for the counters.

\subsection{Error-Floor Levels of the Proposed Threshold Model}\label{subsec:step}
Theorem~\ref{thm:slots} holds for any pattern of failures; applied to the threshold model of Definition~\ref{def:step}, in which one slot type fails above the threshold, it gives the level of the error floor.
\begin{corollary}[Error-floor level]\label{cor:heights}
Under (A1)--(A3), let one slot type \(f\) fail above \(\theta\) with NACK ratio \(q_f\) while it carries \(c_f\) new blocks per period, and let the other slots decode. Then
\begin{equation}
p_1=\frac{c_f\,q_f}{N_D+N_S-U-c_f\,q_f}.
\label{eq:p1gen}
\end{equation}
\end{corollary}
\emph{Proof:} See Appendix~\ref{app:slots}.
Three cases occur on this cell.
(a)~If D0 fails (\(q_f=1\)), holds all the unused occasions (\(U\le1\)), and carries a new block on each of its used occasions (\(c_f=1-U\)), the retransmissions being sent in the other full slots, then
\begin{equation}
p_1=\frac{1-U}{N_D+N_S-1}.
\label{eq:p1}
\end{equation}
(b)~If a fully used slot type with \(N_f\) occasions per period fails (\(c_f=N_f\), \(q_f=1\)), then
\begin{equation}
p_1'=\frac{N_f}{N_D+N_S-U-N_f}.
\label{eq:p1full}
\end{equation}
(c)~On DDDDDDDSUU with the special slot failing at a NACK ratio \(q_S\) (\(c_f=N_S=1\)), \(p_1=q_S/(N_D+N_S-U-q_S)\), which is case~(b) when \(q_S=1\) and rises with the unused occasions \(U\) of that pattern.
At \(\eta=1\) on DDDSU both (a) and (b) with \(N_f=1\) give \(1/3\); at \(\eta=0.967\), (a) gives \(0.289\) and (b) gives \(0.349\), because the unused occasions remove failures in case (a) only.
Once the slot fails completely, the height is therefore not a property of the decoder but of the TDD pattern, of which slot fails, and of the new blocks that slot carries.

\subsection{Goodput on the Threshold Model}\label{subsec:chain}
With the level of the error floor (Corollary~\ref{cor:heights}) and the threshold \(\theta\) of Definition~\ref{def:step}, the goodput model no longer needs a measured initial BLER.
At threshold \(\theta\), the highest sub-threshold MCS is
\begin{equation}
m^\star=\max\{m: R_mQ_m\le\theta\}.
\label{eq:mstar}
\end{equation}
\begin{definition}[Goodput on the threshold model]\label{def:chain}
At threshold \(\theta\) and slot occupancy \(\eta\), MCS \(m\) delivers
\begin{equation}
\begin{aligned}
\hat R(m;\theta,\eta)=n_p\Big[&\,n_D\big(p(m;\theta,p_1(\eta))\big)\,T_D(m)\\
&+N_S\, T_S(m)\Big],
\end{aligned}
\label{eq:chain}
\end{equation}
where \(n_D(p)\) is \eqref{eq:nd} at \(\mathrm{iBLER}=p\) and \(p_1(\eta)\) is \eqref{eq:p1}.
\end{definition}
Below the threshold \(n_D(0)=N_D-U\), and on the error floor \eqref{eq:p1} gives \(n_D(p_1)=N_D-1\) for any \(\eta\) with \(U\le1\): the cell then delivers what it would deliver without the failing slot.

\subsection{Operating Point of the Single-BLER-Target Outer Loop}\label{subsec:loop}
In operation the outer loop chooses the MCS, and we now derive where it settles.
Every \(100\,\mathrm{ms}\), OAI's outer loop measures the initial BLER \(w_k\) of the window that has elapsed, the number of first retransmissions divided by the number of first transmissions, filters it as
\begin{equation}
b_k=a\,b_{k-1}+(1-a)\,w_k,\qquad a=0.9,
\label{eq:filter}
\end{equation}
and then raises the MCS by one index if \(b_k<\beta_{\mathrm{lo}}\), lowers it by one index if \(b_k>\beta_{\mathrm{hi}}\), and holds it otherwise.
At a fixed MCS \(m\) whose windows have the constant error \(w(m)\), the filter converges to \(w(m)\), so an MCS can hold indefinitely only if
\begin{equation}
\beta_{\mathrm{lo}}\le w(m)\le\beta_{\mathrm{hi}}.
\label{eq:loopcond}
\end{equation}
On the threshold model \(w(m)=p(m)\) jumps from \(0\) to \(p_1\) above \(m^\star\); on the cell the D0 error rises over about one MCS (Section~\ref{subsec:val_cause}), so we state the operating point for any errors \(w_{\mathrm{lo}}=w(m)\) and \(w_{\mathrm{hi}}=w(m+1)\) of two adjacent MCSs.
\begin{lemma}[Loop operating point]\label{lem:loop}
Let the windows at MCS \(m\) and \(m+1\) have the errors \(w_{\mathrm{lo}}\) and \(w_{\mathrm{hi}}\), with \(m+1\) below the cliff. Then (i)~if \(\beta_{\mathrm{lo}}\le w_{\mathrm{lo}}\le\beta_{\mathrm{hi}}\), the loop can hold \(m\) indefinitely; (ii)~if \(w_{\mathrm{lo}}<\beta_{\mathrm{lo}}<\beta_{\mathrm{hi}}<w_{\mathrm{hi}}\) and
\begin{equation}
(1+a)\beta_{\mathrm{lo}}-a\,w_{\mathrm{lo}}\le w_{\mathrm{hi}}\le\frac{(1+a)\beta_{\mathrm{hi}}-w_{\mathrm{lo}}}{a},
\label{eq:twomcs}
\end{equation}
then once the loop holds at \(m\) it uses only \(m\) and \(m+1\).
\end{lemma}
\emph{Proof:} See Appendix~\ref{app:loop}.
On the threshold model with \(0<\beta_{\mathrm{lo}}<\beta_{\mathrm{hi}}<p_1\), no MCS satisfies \eqref{eq:loopcond}; when \eqref{eq:twomcs} holds, or for the stock parameters treated in Appendix~\ref{app:loop}, the loop, once it holds at \(m^\star\), cycles as in (ii) with \(w_{\mathrm{lo}}=0\) and \(w_{\mathrm{hi}}=p_1\): it crosses the threshold again and again.
In the cycle of (ii) the loop stays at \(m+1\) for \(n_{\mathrm{up}}\) updates, until the filter has risen above \(\beta_{\mathrm{hi}}\), and at \(m\) for \(n_{\mathrm{dn}}\) updates, until it has decayed below \(\beta_{\mathrm{lo}}\).
By \eqref{eq:p1}, \(p_1\) is \(1/3\) on DDDSU at \(\eta=1\), above both stock targets, so the loop keeps the MCS around \(m^\star\) whatever the SINR of the other slots.
Let \(b_0\in[a\beta_{\mathrm{lo}}+(1-a)w_{\mathrm{lo}},\beta_{\mathrm{lo}})\) and \(b_1\in(\beta_{\mathrm{hi}},a\beta_{\mathrm{hi}}+(1-a)w_{\mathrm{hi}}]\) be the filter values at which the MCS is raised and lowered, and let
\begin{equation}
L_{\mathrm{up}}=\ln\frac{w_{\mathrm{hi}}-b_0}{w_{\mathrm{hi}}-\beta_{\mathrm{hi}}},\qquad L_{\mathrm{dn}}=\ln\frac{b_1-w_{\mathrm{lo}}}{\beta_{\mathrm{lo}}-w_{\mathrm{lo}}}.
\label{eq:Lupdn}
\end{equation}
\begin{corollary}[Dwell share]\label{cor:dwell}
In the cycle of Lemma~\ref{lem:loop}(ii), \(n_{\mathrm{up}}\) and \(n_{\mathrm{dn}}\) are the smallest integers that exceed \(L_{\mathrm{up}}/\ln(1/a)\) and \(L_{\mathrm{dn}}/\ln(1/a)\), and the share of time at \(m+1\) is
\begin{equation}
f=\frac{n_{\mathrm{up}}}{n_{\mathrm{up}}+n_{\mathrm{dn}}}\approx\frac{\ln\frac{w_{\mathrm{hi}}-\beta_{\mathrm{lo}}}{w_{\mathrm{hi}}-\beta_{\mathrm{hi}}}}{\ln\frac{w_{\mathrm{hi}}-\beta_{\mathrm{lo}}}{w_{\mathrm{hi}}-\beta_{\mathrm{hi}}}+\ln\frac{\beta_{\mathrm{hi}}-w_{\mathrm{lo}}}{\beta_{\mathrm{lo}}-w_{\mathrm{lo}}}},
\label{eq:dwell}
\end{equation}
where the approximation sets \(b_0=\beta_{\mathrm{lo}}\) and \(b_1=\beta_{\mathrm{hi}}\) and drops the rounding. If the run lengths vary from cycle to cycle, \(f\) is the number of updates at \(m+1\) divided by the number of all updates over the cycles.
\end{corollary}
\emph{Proof:} See Appendix~\ref{app:loop}.
The loop delivers approximately the time average
\begin{equation}
R_{\mathrm{loop}}\approx(1-f)\,R(m)+f\,R(m+1),
\label{eq:rloop}
\end{equation}
with \(R(\cdot)\) from \eqref{eq:goodput} at the errors \(w_{\mathrm{lo}}\) and \(w_{\mathrm{hi}}\). This treats each phase as a fixed-MCS load at the same occupancy and neglects the retransmissions that cross a switch, a few transmissions out of the \(200\) slots of an update window. On the threshold model this time average is below \(\hat R(m^\star)\) whenever the condition of Corollary~\ref{cor:drop} below holds.
On the threshold model with the stock targets on DDDSU, the loop spends about a third of its time above the threshold: \eqref{eq:dwell} gives \(f\approx0.28\) at \(\eta=1\) and \(0.33\) at \(\eta=0.967\). At \(\eta=1\) the floor exceeds the upper bound of \eqref{eq:twomcs}, so Lemma~\ref{lem:loop}(ii) does not apply, and Appendix~\ref{app:loop} proves directly that the loop still uses only the two MCSs, for five and twelve updates.
Raising both targets above the error floor, \(p_1<\beta_{\mathrm{lo}}<\beta_{\mathrm{hi}}\), removes this operating point: every MCS on the floor has \(w<\beta_{\mathrm{lo}}\), so the loop climbs through the floor while the MCS can still rise. Where it then settles lies outside the threshold model; on the cell it is close to the decoding cliff, where further slot types fail (Section~\ref{subsec:val_fix}).

\subsection{Break-Even Point and the Rate Left by the Outer Loop}\label{subsec:gap}
Whether the loop's choice costs rate depends on what the MCS above the threshold deliver.
Let \(N'_D\) and \(N'_S\) be the data resource elements per PRB of the full and special slots, and let
\begin{equation}
\begin{aligned}
\kappa&=\frac{n_D(0)\,N'_D+N_SN'_S}{n_D(p_1)\,N'_D+N_SN'_S}\\
&=\frac{(N_D-U)\,N'_D+N_SN'_S}{(N_D-1)\,N'_D+N_SN'_S},
\end{aligned}
\label{eq:kappa}
\end{equation}
with \(n_D(\cdot)\) from \eqref{eq:nd}; the second form holds for the error floor \eqref{eq:p1}.
Since \(U<1\) on a saturated cell, \(\kappa>1\); on DDDSU at \(\eta=1\), \(\kappa=486/342=1.42\).
Under (A1)--(A3), let \(m'\) be sub-threshold and let \(m\) be above the threshold and below the cliff, at the same \(\eta\); the goodput model \eqref{eq:goodput} then gives
\begin{equation}
\begin{aligned}
R(m)>R(m')\iff\; &n_D(p_1)\,T_D(m)+N_ST_S(m)\\
&>n_D(0)\,T_D(m')+N_ST_S(m').
\end{aligned}
\label{eq:breakeven}
\end{equation}
This comparison of transport-block sizes reduces to one of spectral efficiencies.

\begin{theorem}[Break-even spectral efficiency]\label{thm:breakeven}
For such \(m\) and \(m'\), if the TB sizes are proportional to \eqref{eq:ninfo}, then \(R(m)>R(m')\) if and only if
\begin{equation}
R_mQ_m>\kappa\,R_{m'}Q_{m'}.
\label{eq:breakevenk}
\end{equation}
\end{theorem}
\emph{Proof:} See Appendix~\ref{app:rate}.

\begin{corollary}[Rate drop at the threshold]\label{cor:drop}
Under the hypothesis of Theorem~\ref{thm:breakeven}, if \(R_{m^\star+1}Q_{m^\star+1}<\kappa\,R_{m^\star}Q_{m^\star}\), the first MCS above the threshold delivers less than \(m^\star\).
\end{corollary}
\emph{Proof:} See Appendix~\ref{app:rate}.
On DDDSU with \(\eta\in[0.967,1]\), \(\kappa\in[1.37,1.42]\), while the ratio of adjacent spectral efficiencies is at most \(1.34\) on the 256QAM table above \(0.8\,\mathrm{b/RE}\) and at most \(1.23\) on the 64QAM table above \(0.5\,\mathrm{b/RE}\).
At the thresholds measured on this cell, crossing therefore lowers the rate, although the loop turns back because \(p_1>\beta_{\mathrm{hi}}\) (Lemma~\ref{lem:loop}), not because of this drop.
Applied instead to an MCS well above the threshold, the theorem estimates what the loop leaves unused.

\begin{theorem}[Rate left by the loop]\label{thm:gap}
On the threshold model, let \(m_c\ge m^\star\) be the decoding cliff of Definition~\ref{def:step}, the highest MCS at which only the failing slot type of Corollary~\ref{cor:heights}(a) fails. If the TB sizes are proportional to \eqref{eq:ninfo}, as in Theorem~\ref{thm:breakeven}, and \(R_mQ_m\) increases with \(m\), the best fixed MCS up to \(m_c\) delivers \(G\) times the fixed-MCS rate \(\hat R(m^\star)\), where
\begin{equation}
G=\max_{m\le m_c}\frac{\hat R(m;\theta,\eta)}{\hat R(m^\star;\theta,\eta)}=\max\Big\{1,\;\frac{R_{m_c}Q_{m_c}}{\kappa\,R_{m^\star}Q_{m^\star}}\Big\}.
\label{eq:gap}
\end{equation}
\end{theorem}
\emph{Proof:} See Appendix~\ref{app:rate}.
Here \(G>1\) if and only if \(m_c\) lies above the break-even point of Theorem~\ref{thm:breakeven}; with the quantized TB sizes of the cell the closed form is an approximation.
The closed form assumes the error floor \(p_1\) up to \(m_c\). Above \(m_c\) a second slot type fails; when it fails completely, as in Corollary~\ref{cor:heights}(b), \eqref{eq:nd} at the floor \(p_1'\) gives \(n_D(p_1')=N_D-U-N_f\) (Appendix~\ref{app:rate}), which for \(N_f=1\) is at most the \(N_D-1\) of \eqref{eq:kappa}, so \eqref{eq:gap} evaluated at such an MCS is an upper estimate.
The loss grows with the SINR of the other slots, which raises \(m_c\); a loop that adapts the MCS per slot type removes it:
\begin{corollary}[Per-slot-MCS rate]\label{cor:slot}
Under (A1), if slot type \(s\) carries \(c_s\) new blocks per period at an MCS \(m_s\) that it decodes, no first transmission fails and
\begin{equation}
R_{\mathrm{ps}}=n_p\sum_{s\in\mathcal{S}}c_s\,T_s(m_s),
\label{eq:rslotg}
\end{equation}
with \(T_s\) the TB size of slot type \(s\). With the unused occasions on D0 (\(U\le1\)), D0 at \(m^\star\), the other full slots at \(m_D\), and the special slots at \(m_S\), this is
\begin{equation}
\begin{aligned}
R_{\mathrm{ps}}=n_p\big[&(1-U)\,T_D(m^\star)+(N_D-1)\,T_D(m_D)\\
&+N_S\,T_S(m_S)\big].
\end{aligned}
\label{eq:rslot}
\end{equation}
\end{corollary}
\emph{Proof:} See Appendix~\ref{app:rate}.

\subsection{Per-Slot-Type Outer Loop}\label{subsec:psolla}
Corollary~\ref{cor:slot} needs, for every slot type, an MCS that the slot decodes, and these depend on the transmitter, the receiver, and the received power.
We obtain them online with a per-slot-type outer loop: three copies of the stock loop \eqref{eq:filter}, one for D0, one for the other full slots, and one for the special slots, each fed with the first transmissions and the NACKs of its own slot type from the per-slot counters (Section~\ref{subsec:instrument}), with the stock targets and update period.
A loop whose slot type carried three or fewer new blocks in the window lowers its MCS by one index, down to the configured minimum, and with no new block it keeps its filtered error.
A new block takes the MCS of the loop of its slot type, and a retransmission keeps the MCS of its first transmission.
Corollary~\ref{cor:slot} is the zero-failure benchmark of this controller: the loops keep the positive stock targets, so some first transmissions fail, and the delivered rate is \(n_p\sum_{s,m}c_{s,m}T_s(m)\) with the new blocks \(c_{s,m}\) actually sent by slot type \(s\) at MCS \(m\), which we reconstruct approximately from the per-slot counts and the MCS dwell of each loop in Section~\ref{subsec:val_theory}.
The scheduler needs neither the threshold nor a hand-set MCS; it changes only which counters each loop reads.

\section{Implementation of the PGTN Testbed}\label{sec:testbed}
PGTN integrates upstream open-source software and commercial SDRs on one node; its contribution is that integration and the instrumentation of Section~\ref{subsec:instrument}, which turns the bring-up of a COTS UE into a measurement.

\subsection{Testbed Architecture and O-RAN Network Elements}\label{subsec:arch}
\begin{figure*}[!t]
\centering
\includegraphics[width=\textwidth]{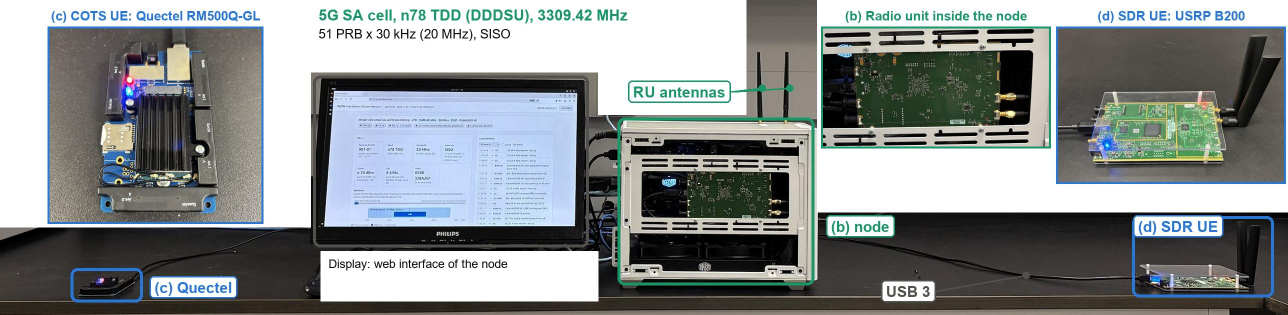}
\caption{The PGTN private network on the bench: the node (core network, gNB, and near-RT RIC on one PC) with the radio-unit antennas and its display, the COTS UE, and the second USRP, on one line, with the gNB in the middle and \(1\,\mathrm{m}\) to each. Insets: (b)~the radio unit, a USRP B200 on USB~3 inside the node; (c)~the COTS UE on its carrier, with the test SIM; (d)~the second USRP, used as SDR UE or as monitor.}
\label{fig:photo}
\end{figure*}

Fig.~\ref{fig:testbed} shows the node and Fig.~\ref{fig:photo} the bench; Table~\ref{tab:params} gives the hardware and the settings of the testbed, and Table~\ref{tab:cell} the cell.
The gNB is split over F1~\cite{3GPP_TS38401} into a CU, which runs radio resource control (RRC), the packet data convergence protocol (PDCP), and the service data adaptation protocol (SDAP), and a DU, which runs radio link control (RLC), medium access control (MAC), and the physical layer and drives a USRP B200 over USB~3 with one transmit and one receive chain, so the cell is single-input single-output.
The CU and the DU are E2 nodes of FlexRIC, which hosts xApps on the key performance measurement (KPM) service model and on the MAC, RLC, PDCP, and GTP service models of OAI, and the OAI core network runs in containers on the same node.
The RAN thus follows O-RAN in the CU/DU split and the E2 interface, while the radio unit is a USB SDR rather than an O-RAN radio unit on a 7.2x fronthaul.

\begin{table}[t]
\centering
\caption{PGTN Hardware Specifications and Testbed Settings}
\label{tab:params}
\footnotesize
\begin{tabular}{@{}>{\raggedright\arraybackslash}p{0.21\columnwidth}>{\raggedright\arraybackslash}p{\dimexpr0.79\columnwidth-2\tabcolsep\relax}@{}}
\toprule
Item & Value \\
\midrule
Host & AMD Ryzen 9 7900X (24 threads), 32\,GB, Ubuntu 24.04 \\
RAN & OAI 2025.w50, CU and DU over F1 (loopback) \\
Radio unit & USRP B200 (1T1R), USB 3, UHD 4.8.0, internal clock \\
Core, RIC & OAI CN5G (Docker); FlexRIC, E2AP v3, KPM v3.00 \\
Bench & COTS UE, gNB, and second USRP on one line, gNB in the middle, \(1\,\mathrm{m}\) to each \\
Reference gain & TX attenuation \(\mathrm{att}_{\mathrm{tx}}=1\,\mathrm{dB}\) (TX gain \(88.75\) of \(89.75\,\mathrm{dB}\)) \\
Random access & PRACH index 98; preamble target \(-84\,\mathrm{dBm}\); detection threshold \(12\,\mathrm{dB}\) \\
Link control & CSI-RS, SRS; PUSCH/PUCCH SNR targets \(15/20\,\mathrm{dB}\); HARQ feedback delay \(\ge 8\) slots; PDCCH aggregation 2, 4, 8 \\
UEs & Quectel RM500Q-GL (256QAM table), in a VM on the node (first on a laptop, equivalent); OAI \texttt{nr-uesoftmodem} on the second B200 (64QAM table) \\
\bottomrule
\end{tabular}
\end{table}

\subsection{Commercial and Software-Defined User Equipment}\label{subsec:ues}
A COTS UE, here a Quectel RM500Q-GL (firmware RM500QGLABR11A06M4G) with a test SIM, is scheduled on the 256QAM MCS table.
Its host is a virtual machine on the node, whose routes force the test traffic over the air, so one clock times the cell, the modem, and the traffic.
An SDR UE runs \texttt{nr-uesoftmodem} on a second USRP and is scheduled on the 64QAM table, since the OAI UE does not report 256QAM; we patched it to send the PRACH at full scale with \(10\,\mathrm{dB}\) of digital transmit gain~\cite{PGTN_GitHub}.
The same USRP serves, one role at a time, as the spectrum monitor of Section~\ref{subsec:instrument}.

\subsection{UE Attach Procedure and Per-Slot Scheduling at the DU}\label{subsec:procedures}
A UE attaches and is scheduled as in Algorithm~\ref{alg:procedures}, with a protocol data unit (PDU) session and a GTP-U tunnel of its own; the downlink MCS comes from the channel-quality indicator (CQI) and the outer loop (Section~\ref{subsec:loop}).

\begin{algorithm}[t]
\caption{Attach and per-slot scheduling}
\label{alg:procedures}
\SetAlFnt{\footnotesize}
\DontPrintSemicolon
\SetKwBlock{AttachUE}{Attach of UE \(u\) (once):}{}
\SetKwBlock{EverySlot}{Every slot \(n\) (scheduler of the DU):}{}
\AttachUE{
\(u\): sync on the SSB; read the MIB and SIB1\;
\(u\to\) DU: Msg1 (PRACH preamble); DU \(\to u\): Msg2\;
\(u\to\) CU: Msg3 (RRC setup request); CU \(\to u\): Msg4 (RRC setup)\;
\(u\to\) CU: RRC setup complete (NAS registration)\;
\(u\leftrightarrow\) core: registration, security, PDU session\;
}
\EverySlot{
Serve retransmissions first, then new data by proportional fairness\;
Downlink: MCS from CQI and the outer loop; HARQ-ACK \(\ge 8\) slots later\;
Uplink: grant in a downlink slot for a PUSCH in a later uplink slot\;
A NACK or a missed acknowledgment schedules a retransmission of the same transport block\;
}
\end{algorithm}

\subsection{Instrumentation Added for Per-Slot Link Measurements}\label{subsec:instrument}
Five additions complement the logs of the network functions.
(i)~A \emph{spectrum monitor}, the second USRP, records \(1\,\mathrm{s}\) of raw in-phase and quadrature (IQ) samples of the live cell at \(30.72\,\mathrm{Msps}\) on an uncalibrated over-the-air path, which neither the modem nor the gNB logs expose; it serves the power CCDF test of Section~\ref{subsec:ccdf}.
(ii)~\emph{Per-slot counters}, which we added to the DU for logging only~\cite{PGTN_GitHub}, count for every downlink slot index of the frame the first transmissions, the negative acknowledgments (NACKs), and the missed acknowledgments (DTX), and so split the initial BLER by slot type (Theorem~\ref{thm:slots}).
(iii)~\emph{MCS pinning} in the DU configuration clamps the output of the outer loop, which keeps running, so the HARQ and error counters behave as in the stock code.
(iv)~The DU logs the MCS and the filtered initial BLER of the outer loop at every update, and (v)~an optional per-slot-type outer loop (Section~\ref{subsec:psolla}) sets the MCS of new blocks when it is enabled at DU start~\cite{PGTN_GitHub}.
Each network function runs as a system service with a versioned configuration, so each result refers to a commit.

\section{Measurement Campaigns, Validation, and Numerical Results}\label{sec:validation}
We answer three questions on the radio cell, in order: what the stock network delivers, why, and how to fix it; the validation of the analysis is collected in Section~\ref{subsec:val_theory}.

\subsection{Bench, Measurement Campaigns, and Methodology}\label{subsec:campaigns}
The received power is varied by the RF attenuation \(\mathrm{att}_{\mathrm{tx}}\) of the radio unit, on the bench of Fig.~\ref{fig:photo}.
Eight campaigns give 610 cases and 780 loads (Table~\ref{tab:camp}).
A case is one DU configuration, applied after a restart of the network functions, followed by its loads, of \(60\,\mathrm{s}\) each, or \(30\,\mathrm{s}\) with a pinned MCS.
Every case outside campaign X is repeated two to five times, interleaved with the other cases of its campaign, so that a drift of the bench does not look like a difference between cases, and campaign T is repeated on a second day.
Per load we record the DU counters at its start and end, the DU report of each UE every \(2\,\mathrm{s}\), every update of the outer loop, the iPerf3 report of the receiver, and the RSRP and SNR that the modem reports; a light load also carries a ping from the data network every \(0.2\,\mathrm{s}\).
In campaign X the monitor \(\mathsf{M}\) takes five \(1\)-s captures per setting, with \(\xi_0=8\,\mathrm{dB}\), \(\tau=5\%\), and \(\delta=10^{-3}\) in Definition~\ref{def:ccdf}; the lower backoffs keep \(\Delta P_{\mathrm{tx}}\) of \eqref{eq:ptx} constant, so only the digital headroom shrinks, and the last setting is the negative control.

\begin{table}[t]
\centering
\caption{Measurement Campaigns}
\label{tab:camp}
\footnotesize
\setlength{\tabcolsep}{3pt}
\begin{tabular}{@{}l>{\raggedright\arraybackslash}p{0.53\columnwidth}r>{\raggedright\arraybackslash}p{0.225\columnwidth}@{}}
\toprule
 & Varied (repetitions) & Loads & Tests \\
\midrule
B & stock loop, \(\mathrm{att}_{\mathrm{tx}}\in\{1,4,7,10,13,16\}\,\mathrm{dB}\); UDP and TCP (5) & 60 & loop, goodput \\
F & MCS pinned: \(0\)--\(27\) at \(\mathrm{att}_{\mathrm{tx}}=1\) (3), \(14\)--\(27\) at \(7\) and \(13\) (2); SDR UE, 64QAM table (2) & 160 & Theorems~\ref{thm:slots}--\ref{thm:gap}, goodput \\
T & MCS \(5\)--\(13\) pinned at the six gains (2), on two days & 216 & threshold \\
S & DDDDDDDSUU; parts of \(48\), \(47\), \(24\) PRBs; MCS pinned (2) & 80 & Corollary~\ref{cor:heights}, threshold \\
X & monitor IQ (\(5\times1\,\mathrm{s}\) each): \(\mathrm{att}_{\mathrm{tx}}=12\) to \(1\) at \(\mathrm{bo}_{\mathrm{tx}}=36\); \(\mathrm{bo}_{\mathrm{tx}}=30\), \(24\); MCS \(2\) to \(15\) & 10 & CCDF test, cause \\
U & uplink, MCS pinned; COTS UE and SDR UE (2) & 26 & \eqref{eq:ulrate} \\
R & stock loop, raised targets, per-slot-type loop; six gains; UDP, TCP, light UDP with ping (3 or 5) & 216 & Corollary~\ref{cor:slot}, delay \\
D & both UEs loaded; stock and per-slot-type loop (3) & 12 & two UEs \\
\bottomrule
\end{tabular}
\end{table}

We score each model by its relative error
\begin{equation}
e=\frac{R_{\mathrm{meas}}-R_{\mathrm{model}}}{R_{\mathrm{model}}},
\label{eq:err}
\end{equation}
with \(R_{\mathrm{meas}}\) the goodput counted by the DU rather than the iPerf3 rate, since the modem's host drops datagrams under overload.
Loads in which the UE lost its connection are not scored (two), and loads outside the domain of a result are listed but not scored: those whose retransmissions also fail, for \eqref{eq:nd} and Corollary~\ref{cor:heights}, and, for Theorem~\ref{thm:breakeven}, those neither sub-threshold (\(\mathrm{iBLER}<0.05\)) nor on the error floor.
The measured threshold of a setting is the spectral efficiency at which the D0 NACK ratio crosses one half; no constant is fitted anywhere.
The configurations, the patches, the counters, and the scripts that produce every number and figure will be released as open source~\cite{PGTN_GitHub}.
The theory describes a saturated cell below the decoding cliff; the cell is single-antenna and indoor, at one geometry.

\subsection{Power CCDF Test of the Radio Unit}\label{subsec:val_ccdf}
\begin{figure}[t]
\centering
\includegraphics[width=\columnwidth]{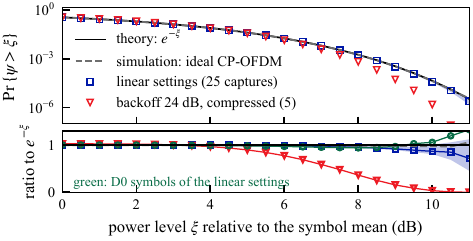}
\caption{Power CCDF test~\eqref{eq:ccdf} (campaign X). Symbol-normalized power of the loaded symbols of D1, D2, and the special slot at the monitor. Solid: theory \eqref{eq:ccdf}; dashed: simulated ideal CP-OFDM of the cell; squares: the five linear settings, \(\mathrm{att}_{\mathrm{tx}}=1\), \(3\), \(6\), \(9\) at \(\mathrm{bo}_{\mathrm{tx}}=36\) and \(7\) at \(30\,\mathrm{dB}\) (\(25\) captures; median, band: range); triangles: backoff \(24\,\mathrm{dB}\), compressed. Lower panel: ratio to \(e^{-\xi}\), with the D0 symbols of the linear settings (circles).}
\label{fig:c1}
\end{figure}

On the linear settings, the loaded symbols of D1, D2, and the special slot follow \eqref{eq:ccdf} at the monitor (Fig.~\ref{fig:c1}): at \(\xi_0=8\,\mathrm{dB}\) the pooled tail and the median over the \(25\) captures are within the \(5\%\) tolerance, and the \(99.9\%\) PAPR is the one that \eqref{eq:papr} predicts.
Single captures scatter around the limit of the tolerance (\(16\) of \(25\) within it, the reference setting just outside), so the test needs several captures.
Part of this offset comes from the reference: because \eqref{eq:psi} divides by the power of the same symbol, the normalized power of \(K\) independent Gaussian tones follows \((1-\xi/K)^{K-1}\), slightly below \(e^{-\xi}\) at the test level; against this finite-symbol reference every linear capture is within the tolerance, and the compressed setting below fails against either reference.
With the backoff reduced by \(12\,\mathrm{dB}\) at the same RF power, the tail drops to about one third of \(e^{-\xi_0}\) and the modem's rate drops: the test detects a compression that matters to the link, whereas a hard clipper at the test level would leave \(\Gamma_{\mathrm{tx}}=39.3\,\mathrm{dB}\) (Appendix~\ref{app:ccdf}), far too high to limit \eqref{eq:sinr}.
The D0 symbols have the same normalized tail as the other slots, so the D0 impairment of Section~\ref{subsec:val_cause} does not flatten the envelope.

\subsection{Performance of the Stock Network}\label{subsec:val_stock}
\begin{figure}[t]
\centering
\includegraphics[width=\columnwidth]{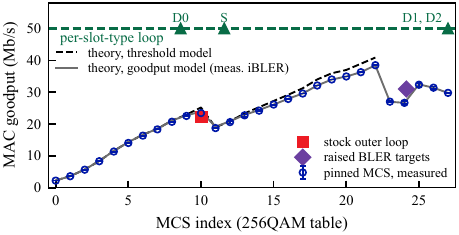}
\caption{Where the stock loop sits (reference gain, COTS UE, saturated downlink). Circles: goodput at every pinned MCS (campaign F, three passes; bars: range); black dashed: theory, goodput on the threshold model \eqref{eq:chain} with the measured threshold \(\theta=2.63\,\mathrm{b/RE}\) and occupancy only; grey: theory, \eqref{eq:goodput} with the measured initial BLER; square: stock loop; diamond: raised targets; green dashed: per-slot-type loop, with triangles at the mean MCS of its three loops (campaign R).}
\label{fig:stock}
\end{figure}

\begin{figure}[t]
\centering
\includegraphics[width=\columnwidth]{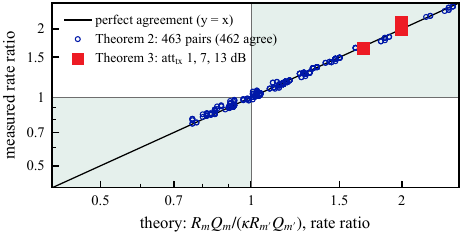}
\caption{Theorems~\ref{thm:breakeven} and~\ref{thm:gap} against the measurement (campaigns F and T). Circles: every pair of a sub-threshold and an error-floor load of the same gain and day, theory \eqref{eq:breakevenk} against the measured rate ratio; squares: \eqref{eq:gap} evaluated at the measured best fixed MCS, against the measured ratio of its rate to that of \(m^\star\), at three gains. Shaded: theory and measurement agree on which load delivers more.}
\label{fig:theorems}
\end{figure}

With the stock outer loop, the goodput of the COTS UE changes by less than one third over the \(15\,\mathrm{dB}\) range of gains (Table~\ref{tab:schemes}), and its errors are concentrated in D0 at every gain.
At the reference gain (Fig.~\ref{fig:stock}), the loop operates around MCS \(10\), just below the drop of the goodput at the threshold, and delivers \(58\%\) of the best measured fixed rate, that of MCS \(22\), and \(45\%\) of the rate of the per-slot-type loop.
From the measured threshold and occupancy alone, the threshold model \eqref{eq:chain} predicts the goodput within \(2\%\) while D0 is the only failing slot, and is up to \(7\%\) high at the threshold itself and once the special slot fails as well.
The drop by one fifth from MCS \(10\) to \(11\) is Corollary~\ref{cor:drop}: the two spectral efficiencies differ by a factor of \(1.06\), far below \(\kappa=1.40\).
Theorem~\ref{thm:breakeven} places \(462\) of \(463\) pairs of a sub-threshold and an error-floor load on the predicted side, with a rate ratio within \(6.7\%\) of the measured one (Fig.~\ref{fig:theorems}).
The best measured fixed MCS lies above the cliff \(m_c\), outside the hypotheses of Theorem~\ref{thm:gap}, so its rate is reported as measured: there the special slot fails on every first transmission and D0 carries retransmissions only (case~(b) of Corollary~\ref{cor:heights}), so the cell delivers nearly what it delivers on the D0-only floor, and the closed form of \eqref{eq:gap}, evaluated at that MCS, stays within \(7\%\) of the measured ratio to \(m^\star\) at the three gains tested.

\subsection{Slot-Dependent Errors and Their Cause}\label{subsec:val_cause}
\begin{figure}[t]
\centering
\includegraphics[width=\columnwidth]{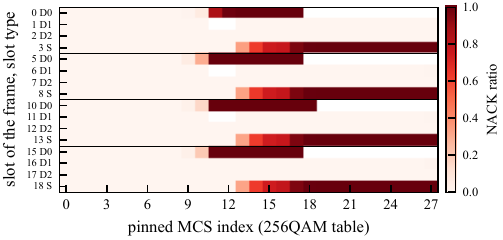}
\caption{First-transmission errors by slot (reference gain, campaign F): NACK ratio of the first transmissions in every downlink slot of the frame against the pinned MCS; white: no new block in that slot.}
\label{fig:mechanism}
\end{figure}

\begin{figure}[t]
\centering
\includegraphics[width=\columnwidth]{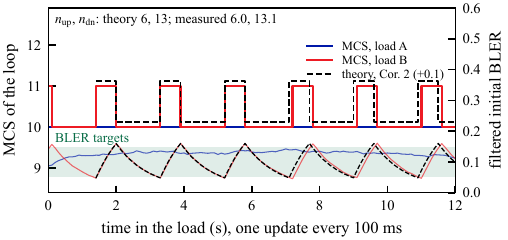}
\caption{Stock outer loop at every update in two loads at \(\mathrm{att}_{\mathrm{tx}}=4\,\mathrm{dB}\) (campaign B), first \(12\,\mathrm{s}\): MCS (thick) and filtered initial BLER (thin), with the band between the two targets. Load A holds MCS \(10\) (Lemma~\ref{lem:loop}(i)); load B cycles between MCS \(10\) and \(11\) (Lemma~\ref{lem:loop}(ii)). Dashed: theory, \eqref{eq:filter} with the measured window errors of load B (\(w_{\mathrm{lo}}=0.011\), \(w_{\mathrm{hi}}=0.287\)) from its first raise, MCS drawn \(0.1\) higher; Corollary~\ref{cor:dwell} gives \(n_{\mathrm{up}}=6\) and \(n_{\mathrm{dn}}=13\) against \(6.0\) and \(13.1\) measured.}
\label{fig:looptrace}
\end{figure}

The per-slot counters show where the errors come from (Fig.~\ref{fig:mechanism}): at the reference gain, D0 fails above MCS \(10\), the special slot from MCS \(13\), and D1 and D2 decode over the whole table.
The D0 threshold persists on narrower bandwidth parts and with a later first PDSCH symbol.
On a \(5\,\mathrm{ms}\) pattern with seven downlink slots, D0 fails at the same MCS, but the scheduler leaves the first slots of that period largely unused, so D0 carries very few new blocks, the initial BLER stays more than an order of magnitude lower, and the goodput does not drop at the threshold; once the special slot fails as well, the floor rises to about the level of case~(c). The frame and the new-block share of the failing slot thus set the level of the floor (Corollary~\ref{cor:heights}).
The outer loop stays near the threshold, as Lemma~\ref{lem:loop} describes (Fig.~\ref{fig:looptrace}): it holds one MCS where the window error of the cell lies between the two targets and otherwise moves between adjacent MCSs, two of them in about three quarters of the loads and only rarely a third.

\begin{figure}[t]
\centering
\includegraphics[width=\columnwidth]{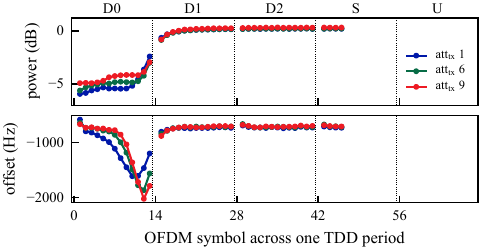}
\caption{Transient of the radio unit in D0: power (top), relative to the median power of the loaded symbols, and carrier offset (bottom) of the loaded symbols across one TDD period at the monitor, at three transmit attenuations (campaign X).}
\label{fig:cause}
\end{figure}

The raw samples of the monitor show a transient in D0, the first downlink slot after the uplink slot (Fig.~\ref{fig:cause}): D0 arrives several decibels below the other slots, and its power and its carrier frequency drift within the slot, while the other slots are flat after a few symbols.
The monitor only receives, at a fixed gain, and the same slot fails at two independent receivers, the COTS UE and the SDR UE, which points to a transient of the radio unit; its profile depends on the output power, not on the MCS or on the digital backoff.
Inter-carrier interference (about \(-25\,\mathrm{dB}\) in \eqref{eq:sinr}) and clipping (Appendix~\ref{app:ccdf}) are, under these models, too weak to explain the failures, so a plausible cause is the channel estimate, which rests on two DMRS symbols and cannot follow a gain and a phase that change within the slot; this places the limit on the spectral efficiency.
Consistently, the threshold does not follow the received power (campaign T): it varies by up to \(20\%\) across the gains, repeats within \(1.5\%\) on two days, and is markedly lower for the SDR UE, so the theory takes \(\theta\) as measured.

\subsection{Validation of the Analysis on Every Load}\label{subsec:val_theory}
\begin{figure*}[!t]
\centering
\includegraphics[width=\textwidth]{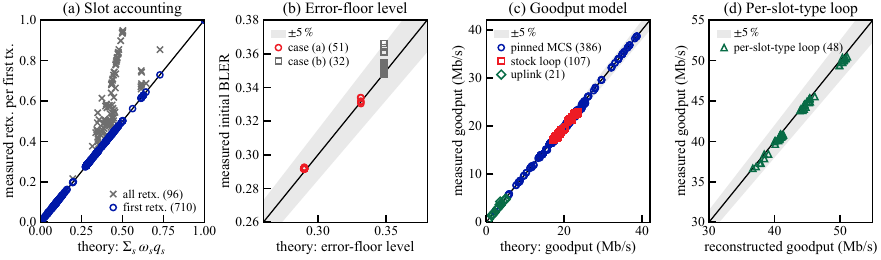}
\caption{Validation of the analysis on every scored load, with measured inputs and no fitted parameter: theory (horizontal axes) against measurement. (a)~Theorem~\ref{thm:slots}: first retransmissions per first transmission against \(\sum_s\omega_sq_s\) of the per-slot counters; crosses: all retransmissions where retransmissions fail again, outside (A2). (b)~Corollary~\ref{cor:heights}, cases (a) and (b). (c)~\eqref{eq:goodput} and \eqref{eq:ulrate} with the measured initial BLER: pinned MCS, stock loop with its MCS dwell, uplink. (d)~Reconstruction by \eqref{eq:rslotg} from the measured new blocks per slot type and the MCS dwell of each loop of the per-slot-type loop. Bands: \(\pm5\%\).}
\label{fig:validation}
\end{figure*}

Fig.~\ref{fig:validation} collects every scored load, with measured inputs and no fitted parameter.
On all \(710\) scored downlink loads and under every scheme, the first retransmissions per first transmission agree with \(\sum_s\omega_sq_s\) of the per-slot counters within \(10^{-4}\), a cross-check of the per-slot counters against the HARQ counters (second equality of Theorem~\ref{thm:slots}); beyond the cliff, where retransmissions fail again, the total count of retransmissions exceeds it, outside (A2).
The error-floor levels follow Corollary~\ref{cor:heights} within \(1\%\) in case~(a) and about \(5\%\) in case~(b), and the special-slot share follows \eqref{eq:alphaS} within \(0.004\).
The goodput model \eqref{eq:goodput} is \(1\) to \(2\%\) high on average and at most \(4.3\%\) off, with a pinned MCS and under the stock loop, across gains, bandwidth parts, and TDD patterns.
In the uplink, \eqref{eq:ulrate} is \(3\) to \(4\%\) high for both UEs where the allocation is constant, and up to \(19\%\) off where it alternates within the \(2\)-s report of the DU.
Corollary~\ref{cor:dwell} predicts the run lengths of the stock loop (Fig.~\ref{fig:looptrace}) on the \(32\) loads for which it is finite, with a median measured-to-predicted ratio within \(1\%\) of one and \(26\) loads within \(10\%\); most of the others have a window error next to a target, where \eqref{eq:Lupdn} diverges.
Finally, \eqref{eq:rslotg} reconstructs the goodput of the per-slot-type loop from its per-slot counts and MCS dwell within \(2\%\).

\subsection{Comparison of Three Link-Adaptation Schemes}\label{subsec:val_fix}
\begin{figure*}[!t]
\centering
\includegraphics[width=\textwidth]{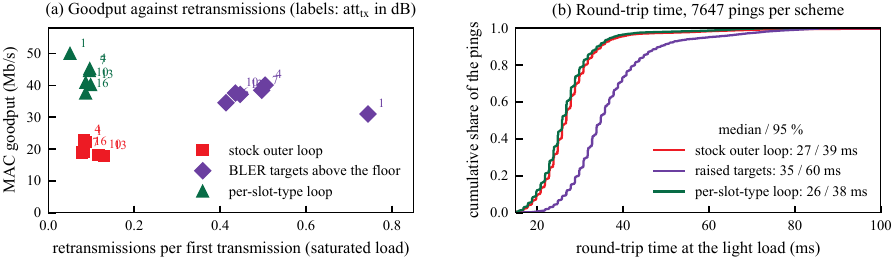}
\caption{Three link-adaptation schemes at six transmit gains (campaign R). (a)~Saturated goodput against the retransmissions per first transmission of the same load (labels: \(\mathrm{att}_{\mathrm{tx}}\) in dB). (b)~Round-trip time of a ping from the data network to the COTS UE during a light UDP load, pooled over the gains and repetitions.}
\label{fig:ratedelay}
\end{figure*}

We compare the stock loop with two remedies at all six gains (Table~\ref{tab:schemes}, Fig.~\ref{fig:ratedelay}): both BLER targets raised above the error floor, to \(0.38\) and \(0.48\), a change of configuration only, and our per-slot-type outer loop (Section~\ref{subsec:psolla}).
The per-slot-type loop delivers \(2.0\) to \(2.4\) times the goodput of the stock loop at every gain, at a comparable initial BLER and a similar round-trip time at a light load; its D0 loop settles near \(m^\star\) and its other loops well above it.
Raised targets recover less, \(1.4\) to \(2.1\) times, at three to eight times the retransmissions per new block and a \(95\%\) round-trip time about one half longer: the loop climbs through the floor to MCSs at which the special slots fail as well and retransmissions sent in D0 fail again.
With the SDR UE loaded on the same cell, the per-slot-type loop more than doubles the goodput of the COTS UE, while the SDR UE keeps about nine tenths of its rate.
Below the reference gain, D1 fails a few MCSs before D2, so a fourth loop for D1 could recover more.

\begin{table}[t]
\centering
\caption{Link-Adaptation Schemes (Campaigns R and D), COTS UE, Saturated UDP Downlink: MAC Goodput \(R\) in Mb/s and Initial BLER}
\label{tab:schemes}
\footnotesize
\setlength{\tabcolsep}{2.5pt}
\begin{tabular}{@{}rrcccccc@{}}
\toprule
\(\mathrm{att}_{\mathrm{tx}}\) & RSRP & \multicolumn{2}{c}{Stock loop} & \multicolumn{2}{c}{Raised targets} & \multicolumn{2}{c}{Per-slot-type loop} \\
\cmidrule(lr){3-4}\cmidrule(lr){5-6}\cmidrule(l){7-8}
(dB) & (dBm) & \(R\) & iBLER & \(R\) & iBLER & \(R\) & iBLER \\
\midrule
1 & \(-91\) & 22.3 & 0.09 & 31.0 & 0.74 & 50.0 & 0.05 \\
4 & \(-94\) & 22.8 & 0.08 & 40.1 & 0.50 & 45.1 & 0.10 \\
7 & \(-96\) & 18.9 & 0.08 & 38.5 & 0.50 & 44.5 & 0.10 \\
10 & \(-99\) & 18.1 & 0.12 & 37.6 & 0.44 & 40.8 & 0.09 \\
13 & \(-102\) & 17.8 & 0.13 & 37.1 & 0.45 & 40.1 & 0.10 \\
16 & \(-105\) & 19.1 & 0.08 & 34.5 & 0.41 & 37.5 & 0.09 \\
\midrule
\multicolumn{2}{@{}l}{RTT\(^\dagger\) (ms)} & \multicolumn{2}{c}{27 / 39} & \multicolumn{2}{c}{35 / 60} & \multicolumn{2}{c}{26 / 38} \\
\multicolumn{2}{@{}l}{Two UEs, UDP\(^\ddagger\)} & \multicolumn{2}{c}{11.3 + 8.0} & \multicolumn{2}{c}{---} & \multicolumn{2}{c}{26.4 + 7.3} \\
\multicolumn{2}{@{}l}{Two UEs, TCP\(^\ddagger\)} & \multicolumn{2}{c}{11.4 + 5.0} & \multicolumn{2}{c}{---} & \multicolumn{2}{c}{40.9 + 4.4} \\
\bottomrule
\multicolumn{8}{@{}p{\columnwidth}@{}}{\scriptsize iBLER: all retransmissions per new block (Definition~\ref{def:ibler}). \(^\dagger\)Median / \(95\%\) round-trip time at a light load, all gains. \(^\ddagger\)COTS UE + SDR UE, \(\mathrm{att}_{\mathrm{tx}}=1\).}
\end{tabular}
\end{table}

\section{Conclusion}\label{sec:conclusion}
We implemented PGTN, an O-RAN standalone private network on a single node that serves a COTS modem over the air, records the waveform on a second radio, and logs errors per slot.
We proposed a model chain from the transmitter to the goodput and a theory of the slot-limited link, and we validated the slot accounting, the error-floor levels, the goodput model, the dwell of the outer loop, and the break-even ordering on the radio cell, with measured inputs and no fitted parameter.
One impaired slot of a TDD frame puts a floor under the initial BLER, at a level set by the frame and by the share of new blocks that the slot carries, and the stock single-target outer loop settles at that slot's limit; link adaptation should therefore act per slot type, which about doubles the goodput at a comparable retransmission ratio and a similar light-load round-trip time.
Future work will model how the transient and the threshold depend on the output power and on the receiver, let an xApp set the per-slot-type policy, and extend the theory beyond the decoding cliff.

\appendices
\section{Proof of Theorem~\ref{thm:slots} and Corollary~\ref{cor:heights}}\label{app:slots}
We count over a window of \(W\) periods, as the DU counters do.
Let \(N_{\mathrm{new}}\) and \(N_{\mathrm{re}}\) be the numbers of new and retransmitted TBs in the window, \(N_{\mathrm{new},s}\) the new TBs sent in slot type \(s\), and \(N_{F,s}\) those whose first transmission failed, so that \(c_s=N_{\mathrm{new},s}/W\), \(q_s=N_{F,s}/N_{\mathrm{new},s}\), and \(F=\sum_sN_{F,s}/W\).
By (A1), each of the \(OW\) used occasions carries one TB, so \(N_{\mathrm{new}}+N_{\mathrm{re}}=OW\).
By (A2), every failed first transmission is followed by exactly one retransmission, which succeeds, so \(N_{\mathrm{re}}=FW+b\), where \(|b|\le H\) counts the HARQ processes whose first transmission and retransmission fall on opposite sides of a window edge, and \(H\le16\) is the number of downlink HARQ processes.
Per period, \(n_{\mathrm{re}}=N_{\mathrm{re}}/W=F+b/W\) and \(n_{\mathrm{new}}=O-F-b/W\); since \(H/W<0.0014\) for a load of \(30\,\mathrm{s}\) or more (\(W\ge12000\) on DDDSU; \(W\ge6000\) and \(H/W<0.0027\) on the \(5\,\mathrm{ms}\) pattern) and vanishes as \(W\to\infty\), we drop \(b/W\) and obtain \(n_{\mathrm{re}}=F\) and \(n_{\mathrm{new}}=O-F\).
Then \(\mathrm{iBLER}=n_{\mathrm{re}}/n_{\mathrm{new}}=F/(O-F)\), which is the first equality of \eqref{eq:identity}, and \(\mathrm{iBLER}/(1+\mathrm{iBLER})=F/O\), which is \eqref{eq:eps}.
By definition \(\omega_s=N_{\mathrm{new},s}/N_{\mathrm{new}}=c_s/n_{\mathrm{new}}\), so \(\sum_s\omega_sq_s=\sum_sc_sq_s/(O-F)=F/(O-F)=\mathrm{iBLER}\), which is the second.
Under (A3) the special slots carry no retransmission; fully used, they carry \(c_S=N_S\) new blocks, and \(\omega_S=N_S/(O-F)=N_S(1+\mathrm{iBLER})/O\) by \eqref{eq:eps}, which is \eqref{eq:alphaS}; the full slots carry the remaining \(O-F-N_S=(N_D-U-\mathrm{iBLER}\,N_S)/(1+\mathrm{iBLER})\) new blocks, which is \eqref{eq:nd}.

For the corollary, only slot type \(f\) fails, so \(F=c_fq_f\), and \eqref{eq:identity} gives \eqref{eq:p1gen}.
In case (a), \(c_f=1-U\) and \(q_f=1\), and the denominator is \(N_D+N_S-U-(1-U)=N_D+N_S-1\), which gives \eqref{eq:p1}.
In case (b), \(c_f=N_f\) and \(q_f=1\), which gives \eqref{eq:p1full}.
In case (c), \(c_f=N_S=1\), which gives \(p_1=q_S/(N_D+N_S-U-q_S)\), that is, \(q_S/(8-U-q_S)\) on DDDDDDDSUU. \hfill\IEEEQED

\section{Proofs of Lemma~\ref{lem:loop} and Corollary~\ref{cor:dwell}}\label{app:loop}
\emph{Lemma~\ref{lem:loop}.}
(i) At \(m\) the filter moves monotonically towards \(w_{\mathrm{lo}}\in[\beta_{\mathrm{lo}},\beta_{\mathrm{hi}}]\); started in the band, it stays in it, neither rule fires, and the loop holds \(m\).
(ii) Let the loop hold at \(m\), that is, \(\beta_{\mathrm{lo}}\le b\le\beta_{\mathrm{hi}}\).
The filter decays towards \(w_{\mathrm{lo}}<\beta_{\mathrm{lo}}\) without leaving the band upwards, and the MCS is raised at the first value \(b_0<\beta_{\mathrm{lo}}\), for which \(b_0\ge a\beta_{\mathrm{lo}}+(1-a)w_{\mathrm{lo}}\).
At \(m+1\) the next value is \(a\,b_0+(1-a)w_{\mathrm{hi}}\ge a^2\beta_{\mathrm{lo}}+a(1-a)w_{\mathrm{lo}}+(1-a)w_{\mathrm{hi}}\ge\beta_{\mathrm{lo}}\) by the left inequality of \eqref{eq:twomcs}, and the filter then rises monotonically towards \(w_{\mathrm{hi}}\), so the MCS is not raised again; it is lowered at the first value \(b_1>\beta_{\mathrm{hi}}\), for which \(b_1\le a\beta_{\mathrm{hi}}+(1-a)w_{\mathrm{hi}}\).
Back at \(m\) the next value is \(a\,b_1+(1-a)w_{\mathrm{lo}}\le a^2\beta_{\mathrm{hi}}+a(1-a)w_{\mathrm{hi}}+(1-a)w_{\mathrm{lo}}\le\beta_{\mathrm{hi}}\) by the right inequality of \eqref{eq:twomcs}, so the MCS is not lowered again, and the filter decays as before.
The loop therefore never leaves \(\{m,m+1\}\).
On the threshold model, the filter falls below \(\beta_{\mathrm{lo}}>0\) after finitely many updates at a sub-threshold MCS, where \(w=0\), and rises above \(\beta_{\mathrm{hi}}\) above the threshold, where \(w\ge p_1>\beta_{\mathrm{hi}}\), so no MCS holds indefinitely.

\emph{Stock targets at \(\eta=1\).}
Here \(w_{\mathrm{lo}}=0\), \(w_{\mathrm{hi}}=1/3\), and the MCS is raised at \(b_0\in[0.045,0.05)\).
At \(m+1\) the filter is \(b_j=1/3-(1/3-b_0)\,0.9^j\), which increases with \(b_0\): \(b_1\ge0.073>\beta_{\mathrm{lo}}\), \(b_4\le0.1475<\beta_{\mathrm{hi}}\), and \(0.1630\le b_5\le0.1661\), so the MCS is lowered after exactly five updates.
At \(m\) the filter is \(0.9^j\,b_5\): \(0.9\,b_5<\beta_{\mathrm{hi}}\), \(0.9^{11}b_5\ge0.0511>\beta_{\mathrm{lo}}\), and \(0.0460\le0.9^{12}b_5\le0.0469\), so the MCS is raised after exactly twelve updates at a value again in \([0.045,0.05)\), and the cycle repeats.
The same argument at \(\eta=0.967\), where \(w_{\mathrm{hi}}=0.868/3\approx0.2893\), gives six and twelve updates.

\emph{Corollary~\ref{cor:dwell}.}
At \(m+1\) every window has the error \(w_{\mathrm{hi}}\), so \(j\) updates after the MCS has been raised the filter is \(w_{\mathrm{hi}}-(w_{\mathrm{hi}}-b_0)a^j\), which exceeds \(\beta_{\mathrm{hi}}\) when \(a^j<(w_{\mathrm{hi}}-\beta_{\mathrm{hi}})/(w_{\mathrm{hi}}-b_0)\); at \(m\) the filter is \(w_{\mathrm{lo}}+(b_1-w_{\mathrm{lo}})a^j\), which falls below \(\beta_{\mathrm{lo}}\) when \(a^j<(\beta_{\mathrm{lo}}-w_{\mathrm{lo}})/(b_1-w_{\mathrm{lo}})\).
This gives \(n_{\mathrm{up}}\), \(n_{\mathrm{dn}}\), and, since the two phases alternate, \(f\).
On the saturated cell every used occasion carries one transmission at either MCS (A1), so \(f\) is approximately the share of transmissions at \(m+1\), and the rate is approximately the time average of the two fixed-MCS rates, which is \eqref{eq:rloop}; on the threshold model this average lies below \(\hat R(m^\star)\) when \(\hat R(m^\star+1)<\hat R(m^\star)\), which is Corollary~\ref{cor:drop}. \hfill\IEEEQED

\section{Proofs of Theorems~\ref{thm:breakeven} and~\ref{thm:gap} and Corollaries~\ref{cor:drop} and~\ref{cor:slot}}\label{app:rate}
\emph{Theorem~\ref{thm:breakeven}.}
By \eqref{eq:goodput}, \(R(m')=n_p[n_D(0)T_D(m')+N_ST_S(m')]\), with \(n_D(0)=N_D-U\), and \(R(m)=n_p[n_D(p_1)T_D(m)+N_ST_S(m)]\); the common factor \(n_p>0\) cancels, which gives \eqref{eq:breakeven}.
With \(T_x(m)=N'_x\,n_{\mathrm{PRB}}\,R_mQ_m\) for \(x\in\{D,S\}\), the condition reads \(R_mQ_m\,[n_D(p_1)N'_D+N_SN'_S]>R_{m'}Q_{m'}\,[n_D(0)N'_D+N_SN'_S]\), that is, \eqref{eq:breakevenk}.
For the error floor \eqref{eq:p1}, \(1+p_1=(N_D+N_S-U)/(N_D+N_S-1)\) and \(N_D-U-p_1N_S=(N_D-1)(N_D+N_S-U)/(N_D+N_S-1)\), so \(n_D(p_1)=N_D-1\), which is the second form of \eqref{eq:kappa}.
\emph{Corollary~\ref{cor:drop}} is the theorem with \(m=m^\star+1\) and \(m'=m^\star\).

\emph{Theorem~\ref{thm:gap}.}
We compare every fixed MCS with \(\hat R(m^\star)\).
A fixed MCS \(m\le m^\star\) is sub-threshold and delivers at most \(\hat R(m^\star)\), because, under the hypothesis, the TB sizes increase with \(m\).
A fixed MCS with \(m^\star<m\le m_c\) is on the error floor, where \(\hat R(m)\propto n_D(p_1)T_D(m)+N_ST_S(m)\) increases with \(m\) under the same hypothesis, so the best of them is \(m_c\).
Hence \(G=\max\{1,\hat R(m_c)/\hat R(m^\star)\}\), the linear form of the ratio is \(R_{m_c}Q_{m_c}/(\kappa R_{m^\star}Q_{m^\star})\), and \(G>1\) is the condition of Theorem~\ref{thm:breakeven} with \(m=m_c\), \(m'=m^\star\).
For the floor \eqref{eq:p1full}, with \(O=N_D+N_S-U\), \(1+p_1'=O/(O-N_f)\) and \(N_D-U-p_1'N_S=O\,(O-N_S-N_f)/(O-N_f)\), so \eqref{eq:nd} gives \(n_D(p_1')=O-N_S-N_f=N_D-U-N_f\).

\emph{Corollary~\ref{cor:slot}.}
Every first transmission decodes, so \(F=0\) and every used occasion carries a new block; slot type \(s\) carries \(c_s\) of them per period at \(m_s\), which gives \eqref{eq:rslotg}.
With the unused occasions on D0, D0 carries \(1-U\) new blocks at \(m^\star\), the other \(N_D-1\) full slots carry one each at \(m_D\), and the \(N_S\) special slots one each at \(m_S\), which gives \eqref{eq:rslot}. \hfill\IEEEQED

\section{PAPR Quantile and Hard-Clipper Distortion}\label{app:ccdf}
\emph{PAPR quantile.} We recall the standard approximation by independent samples~\cite{Ochiai_TCOM_2001}. If the \(K\) values of \(\psi\) of a symbol are independent and exponential with unit mean, their maximum is below \(\xi\) when all are, so \(\Pr\{\mathrm{PAPR}>\xi\}=1-(1-e^{-\xi})^K\), and solving \((1-e^{-\xi})^K=1-\delta\) gives the \((1-\delta)\)-quantile
\begin{equation*}
\xi_{1-\delta}=-\ln\!\big(1-(1-\delta)^{1/K}\big)=\ln\frac{K}{\delta}-\frac{\delta}{2}+O\Big(\delta^2,\frac{\delta}{K}\Big).
\end{equation*}
For \(K=612\) and \(\delta=10^{-3}\), both quantiles give \(11.25\,\mathrm{dB}\).

\emph{Hard clipper.} We recall the analysis of a clipped Gaussian signal~\cite{Ochiai_TCOM_2002} in the notation of the test. Let \(x\) be circular complex Gaussian with unit power, \(r=|x|\), so that \(r^2\) is exponential with unit mean, and let the transmitter output \(g=x\) for \(|x|^2\le\lambda\) and \(g=\sqrt\lambda\,x/|x|\) otherwise.
Then \(|g|^2=\min(r^2,\lambda)\), so \(\Pr\{|g|^2>t\}=e^{-t}\) for \(t<\lambda\) and zero above, and \(\mathrm{E}|g|^2=\int_0^\lambda e^{-t}\mathrm{d}t=1-e^{-\lambda}\); dividing by the mean, the normalized power \(\psi'=|g|^2/\mathrm{E}|g|^2\) has \(\Pr\{\psi'>\xi\}=e^{-\xi(1-e^{-\lambda})}\) for \(\xi<\lambda/(1-e^{-\lambda})\) and zero above.
Define \(a=\mathrm{E}[gx^*]/\mathrm{E}|x|^2\) and \(d=g-a x\), so that \(g=a x+d\) with \(\mathrm{E}[x^*d]=\mathrm{E}[gx^*]-a\,\mathrm{E}|x|^2=0\) by construction (the Bussgang decomposition). Since \(g\) has the phase of \(x\), \(gx^*=r\min(r,\sqrt\lambda)\), and \(a=\mathrm{E}[r\min(r,\sqrt\lambda)]=\int_0^\lambda te^{-t}\mathrm{d}t+\sqrt\lambda\int_\lambda^\infty\sqrt t\,e^{-t}\mathrm{d}t\); integrating by parts, \(\int_\lambda^\infty\sqrt t\,e^{-t}\mathrm{d}t=\sqrt\lambda\,e^{-\lambda}+\frac{\sqrt\pi}{2}\mathrm{erfc}\sqrt\lambda\), and the sum is
\begin{equation*}
a=1-e^{-\lambda}+\tfrac{\sqrt{\pi\lambda}}{2}\,\mathrm{erfc}\sqrt\lambda.
\end{equation*}
This is the attenuation factor of~\cite{Ochiai_TCOM_2002}. Orthogonality gives \(\mathrm{E}|g|^2=a^2+\mathrm{E}|d|^2\), so the signal-to-distortion ratio \(\Gamma_{\mathrm{tx}}\) satisfies
\begin{equation*}
\frac{1}{\Gamma_{\mathrm{tx}}}=\frac{\mathrm{E}|d|^2}{a^2}=\frac{1-e^{-\lambda}-a^2}{a^2}=\frac{e^{-\lambda}}{2\lambda}\big(1+O(1/\lambda)\big),
\end{equation*}
where the last form uses the large-argument expansion of \(\mathrm{erfc}\).

A clipped signal thus has no tail above \(\lambda/(1-e^{-\lambda})\approx\lambda\). For a clipping level at the test level, \(\lambda=\xi_0\), the last equation gives \(\Gamma_{\mathrm{tx}}=39.3\,\mathrm{dB}\) for \(\xi_0=8\,\mathrm{dB}\) and \(57.0\,\mathrm{dB}\) for \(10\,\mathrm{dB}\).
Moreover, \(1/\Gamma_{\mathrm{tx}}\) decreases strictly with \(\lambda\). Let \(I=\int_0^\lambda te^{-t}\mathrm{d}t\) and \(J=\int_\lambda^\infty\sqrt t\,e^{-t}\mathrm{d}t\), so that \(a=I+\sqrt\lambda\,J\), \(\mathrm{E}|g|^2=I+\lambda e^{-\lambda}\), and \(\mathrm{d}a/\mathrm{d}\lambda=J/(2\sqrt\lambda)\). Then \(a^3\,\mathrm{d}\big(\mathrm{E}|g|^2/a^2\big)/\mathrm{d}\lambda=e^{-\lambda}a-\mathrm{E}|g|^2J/\sqrt\lambda=I\,(e^{-\lambda}-J/\sqrt\lambda)<0\), because \(I>0\) and \(J>\sqrt\lambda\,e^{-\lambda}\).
Since \(1/\Gamma_{\mathrm{tx}}\) decreases with \(\lambda\) from \(4/\pi-1\), its value for a constant envelope, a hard clipper that leaves the tail intact up to \(\xi_0\) has a clipping level of about \(\xi_0\) or more, and therefore a \(\Gamma_{\mathrm{tx}}\) of about the value above or more.
This statement assumes a flat monitor path well above its noise and a memoryless hard clipper; it is not a measured bound on the distortion of the radio unit, and it does not give the clipping level at which a given receiver fails.

\balance
\input{manuscript_pgtn.bbl}

\end{document}